\documentclass[12pt,a4paper]{article}
\usepackage[a4paper,hmargin=28mm,top=25mm,bottom=24mm]{geometry}
\usepackage{amsmath,amssymb,amsthm}
\usepackage{microtype}
\usepackage[numbers,square,sort&compress]{natbib}
\usepackage[hidelinks]{hyperref}
\usepackage{tikz}
\usetikzlibrary{arrows.meta}
\tikzset{
  bjq graph/.style={
    x=1cm, y=1cm,
    >=Stealth,
    every node/.style={font=\small, inner sep=2.3pt}
  },
  bjq node/.style={
    draw=black, rounded corners=2pt, fill=white, line width=.65pt,
    minimum height=5.8mm, minimum width=7mm
  },
  bjq arrow/.style={
    -{Stealth[length=2.45mm,width=1.75mm]}, line width=1.05pt,
    shorten <=.3mm, shorten >=.4mm
  }
}

\newcommand{\BJQGraphRoots}{%
  \node[bjq node] (C) at (6.92,1.72) {$C$};
  \node[bjq node] (X) at (5.60,-1.20) {$X$};
  \node[bjq node] (V1) at (2.90,-1.20) {$V_1$};
}

\newcommand{\BJQDurationNodes}[8]{%
  \node[bjq node] (T1) at (2.90,.38) {$#1$};
  \node[bjq node] (Y1) at (#6,.38) {$#2$};
  \node[bjq node] (T2) at (#7,.38) {$#3$};
  \node[bjq node] (Y2) at (#8,.38) {$#4$};
  \node[bjq node] (V2) at (#7,-1.20) {$#5$};
  \coordinate (T2CurveControl) at (#7,.98);
  \coordinate (V2LowerTurn) at (#7,-2.24);
}

\newcommand{\BJQObservedNodes}{%
  \node[bjq node] (A1) at (.90,.38) {$A_1$};
  \node[bjq node] (A2) at (7.10,.38) {$A_2$};
  \BJQDurationNodes{T_1}{Y_1}{T_2}{Y_2}{V_2}{4.90}{9.10}{11.10}
}

\newcommand{\BJQSplitNode}[6]{%
  \begin{scope}[shift={(#2,#3)}]
    \path[fill=white] (-#4,-.29) rectangle (0,.29);
    \path[fill=black!12] (0,-.29) rectangle (.54,.29);
    \draw[line width=.65pt] (-#4,-.29) rectangle (.54,.29);
    \draw[line width=.65pt] (0,-.29) -- (0,.29);
    \node[inner sep=0pt] at ({-#4/2},0) {$#5$};
    \node[inner sep=0pt] at (.27,0) {$#6$};
    \coordinate (#1RandomWest) at (-#4,0);
    \coordinate (#1RandomSouth) at ({-#4/2},-.29);
    \coordinate (#1FixedEast) at (.54,0);
    \coordinate (#1FixedSouth) at (.27,-.29);
  \end{scope}
}

\newcommand{\BJQSWIGNodes}[6]{%
  \BJQSplitNode{A1}{1.02}{.38}{.54}{A_1}{a_1}
  \BJQSplitNode{A2}{#5}{.38}{#6}{#1}{a_2}
  \BJQDurationNodes{T_1(a_1)}{Y_1(a_1)}{#2}{#3}{#4}{4.65}{9.40}{11.84}
}

\newcommand{\BJQCommonArrows}[1][(5.64,.60) and (6.02,1.00)]{%
  \draw[bjq arrow] (V1) -- (T1);
  \draw[bjq arrow] (V2) -- (T2);
  \draw[bjq arrow] (X.north west) -- (T1.south east);
  \draw[bjq arrow] (X.north)
    .. controls #1 .. (7.45,.96)
    .. controls (8.46,.93) and (T2CurveControl) .. (T2.north);
  \draw[bjq arrow] (T1) -- (Y1);
  \draw[bjq arrow] (T2) -- (Y2);
  \draw[bjq arrow] (C.south west) -- (Y1.north east);
  \draw[bjq arrow] (C.east) -- (Y2.north west);
}

\newcommand{\BJQActionArrows}[2]{%
  \draw[bjq arrow] (#1) -- (T1.west);
  \draw[bjq arrow] (#2) -- (T2.west);
}

\newcommand{\BJQAssignmentArrows}[5][0mm]{%
  \draw[bjq arrow] (V1.north west) -- (#2);
  \draw[bjq arrow] (V2.north west) -- (#3);
  \draw[bjq arrow,rounded corners=10pt]
    (X.south west) -- (4.79,-1.70) -- (.03,-1.70)
    -- (.03,.38) -- (#4);
  \draw[bjq arrow] (X.north east) -- ([xshift=#1]#5);
}

\newcommand{\BJQCarryoverArrow}[1]{%
  \draw[bjq arrow,rounded corners=8pt,
        preaction={draw=white,arrows=-,line width=4pt}]
    (#1) -- ++(0,-2.33) -- (V2LowerTurn) -- (V2.south);
}

\newcommand{\BJQTrialDAG}{%
  \begin{tikzpicture}[bjq graph]
    \node[anchor=west,font=\small\bfseries] at (.00,1.72) {A};
    \BJQGraphRoots
    \BJQObservedNodes
    \BJQCommonArrows
    \BJQActionArrows{A1.east}{A2.east}
  \end{tikzpicture}%
}

\newcommand{\BJQObservationalDAG}{%
  \begin{tikzpicture}[bjq graph]
    \node[anchor=west,font=\small\bfseries] at (.00,1.72) {B};
    \BJQGraphRoots
    \BJQObservedNodes
    \BJQCommonArrows
    \BJQActionArrows{A1.east}{A2.east}
    \BJQAssignmentArrows[-2.3mm]{[xshift=1.8mm]A1.south}{A2.south}{A1.west}{A2.south}
    \BJQCarryoverArrow{A1.south}
  \end{tikzpicture}%
}

\newcommand{\BJQTrialSWIG}{%
  \begin{tikzpicture}[bjq graph]
    \node[anchor=west,font=\small\bfseries] at (.00,1.72) {A};
    \BJQGraphRoots
    \BJQSWIGNodes{A_2}{T_2(a_2)}{Y_2(a_2)}{V_2}{7.02}{.54}
    \BJQCommonArrows
    \BJQActionArrows{A1FixedEast}{A2FixedEast}
  \end{tikzpicture}%
}

\newcommand{\BJQObservationalSWIG}{%
  \begin{tikzpicture}[bjq graph]
    \node[anchor=west,font=\small\bfseries] at (.00,1.72) {B};
    \BJQGraphRoots
    \BJQSWIGNodes{A_2(a_1)}{T_2(a_1, a_2)}{Y_2(a_1, a_2)}{V_2(a_1)}{7.30}{1.14}
    \coordinate (A2FromX) at ([xshift=-3.7mm]A2RandomSouth);
    \BJQCommonArrows[(5.49,.62) and (5.84,1.04)]
    \BJQActionArrows{A1FixedEast}{A2FixedEast}
    \BJQAssignmentArrows{A1RandomSouth}{A2RandomSouth}{A1RandomWest}{A2FromX}
    \BJQCarryoverArrow{A1FixedSouth}
  \end{tikzpicture}%
}

\newtheorem{assumption}{Assumption}
\newtheorem{proposition}{Proposition}
\newtheorem{theorem}{Theorem}
\DeclareMathOperator*{\argmax}{arg\,max}
\newcommand{\E}{\mathbb{E}}
\newcommand{\Prob}{\mathbb{P}}
\newcommand{\indep}{\perp\!\!\!\perp}
\newcommand{\ind}[1]{\mathbf{1}\{#1\}}
\newcommand{\A}{\mathcal{A}}

\makeatletter
\newcommand{\ps@bjq}{%
  \renewcommand{\@oddhead}{\small Graphical tools for two-stage Q-learning\hfil\thepage}%
  \let\@evenhead\@oddhead
  \let\@oddfoot\@empty
  \let\@evenfoot\@empty
}
\makeatother

\title{Graphical tools for Q-learning in two-stage treatment studies with right-censored outcomes}
\author{%
  Jeongjin Lee\\[0.35em]
  \small Division of Biostatistics, College of Public Health, The Ohio State University\\
  \small 1841 Neil Ave, Columbus, OH 43210, USA\\
  \small Corresponding author\enspace \href{mailto:lee.10449@osu.edu}{lee.10449@osu.edu}%
}
\date{}

\begin{document}
\pagestyle{bjq}
\maketitle

\begin{abstract}
We consider the choice of initial treatment in two-stage studies with right-censored survival outcomes. The first treatment may affect survival before reassessment and the state in which a patient enters the second stage. We use directed acyclic graphs and single-world intervention graphs to identify the first-stage treatment contrast from the full-data law under consistency, conditional exchangeability at each decision and treatment positivity. With right-censored observations, recovering the stage-specific survival means also requires conditionally independent censoring and sufficient follow-up within each covariate and treatment stratum. The contrast combines differences in mean first-stage survival and in mean second-stage survival under optimal subsequent treatment. In the trial graph, a common reassessment-state distribution, common state-specific second-stage means and a common action set make the continuation value the same across first treatments. In the observational graph, the first treatment can change the reassessment-state distribution, and averaging over that distribution can reverse the initial treatment ranking. We illustrate these cases with two analytical examples and show how propensity-score weighting or matching can be combined with Buckley--James imputation in observational studies.
\end{abstract}

\noindent\textbf{Keywords} causal inference, dynamic treatment regimes, propensity scores, survival analysis, single-world intervention graphs

\noindent\textbf{MSC 2020} 62D20, 62N02

\section{Introduction}

In a two-stage clinical study, an initial treatment is followed by reassessment and a second treatment decision. The initial treatment can affect both survival before reassessment and the patient's condition at the second decision. Because the condition at reassessment can influence subsequent survival, the choice based on first-stage survival may differ from the choice based on expected total survival. A trial can randomise whether to switch treatments according to the measured response to the initial treatment \citep{lavori2000}. A sequentially randomised trial can randomise the initial assignment as well as the subsequent treatment decision \citep{murphy2005}. In observational care, clinicians may assign treatment according to the patient's history. In both settings, we seek conditions under which the initial treatment that maximises mean first-stage survival also maximises expected total survival under optimal subsequent care.

A dynamic treatment regime specifies treatment as a function of the history available at each decision \citep{murphy2003}. Q-learning estimates these rules by backward induction \citep{huang2015}. At the second decision, the expected survival under each available treatment is evaluated at the observed reassessment state. For a candidate first treatment, the state-specific maximum is averaged over the reassessment-state distribution under that treatment. The sum of this average and expected first-stage survival gives the value used to compare initial treatments.

For right-censored survival, Buckley--James Q-learning (BJ-Q) uses imputed survival times in the regressions for backward induction. Linear, boosted and deep-learning implementations have been developed \citep{leekimlinear,leekimboost,leekimdeep}. In the linear method, an estimate of optimal second-stage survival is included in the first-stage response \citep{leekimlinear}. Related work uses propensity scores with survival-time imputation to account for nonrandom treatment assignment \citep{lyu2023}.

We describe treatment assignment and survival with directed acyclic graphs and examine conditional exchangeability under fixed assignments with single-world intervention graphs \citep{hernanrobins2020}. Arrows into the treatment nodes indicate which measured variables influence assignment. Directed paths from the first treatment indicate how that choice can affect reassessment and subsequent survival. This formulation gives conditions under which the expected survival under optimal second-stage treatment is common across initial treatments. It also shows how propensity-score weighting or matching can account for treatment selection while retaining the reassessment-state distribution induced by each initial treatment.

Section~\ref{sec:graphs} specifies the treatment and observation processes. Sections~\ref{sec:identification} and~\ref{sec:decision} identify the action values and derive the first-stage contrast under the two graphs. The analytical examples in Section~\ref{sec:examples} distinguish changes in the reassessment state from changes in the continuation value. Section~\ref{sec:bj} uses the identified means to specify the regression targets for BJ-Q.

\section{Survival times, treatment histories and graphs}
\label{sec:graphs}

We consider two consecutive, nonoverlapping treatment stages, with reassessment at the start of the second stage. Let $X$ denote the baseline covariates shared by both stages, $V_1$ the additional covariates measured before stage~1, and $V_2$ the state measured at reassessment. The treatments are $A_1$ and $A_2$. Let $T_k\geq 0$ denote the survival time accrued during stage~$k$, for $k=1,2$. Total survival time from entry into stage~1 is $T_1+T_2$.

At the first decision, the available history is $(X,V_1)$. At the second decision, the history is $(X,V_1,A_1,V_2)$, where $V_2$ can, for example, measure disease severity at reassessment. In the target population, the first stage ends at a nonterminal transition and the second decision is possible under every first treatment. In both graphs, the second-stage treatment and survival nodes have no incoming arrows from $T_1$. The action sets $\A_1$ and $\A_2$ are finite and nonempty. The same set $\A_2$ is available at every history reached by the first-stage actions under consideration.

To describe the observation process, let $C_k$ be the censoring time for stage~$k$. The recorded time is $Y_k=\min(T_k,C_k)$, and the event indicator is $\Delta_k=\ind{T_k\le C_k}$, with ties counted as events. The treatments and covariates are observed for both censored and uncensored records. In the graphs for the recorded times $Y_k$, the root node $C$ represents either a common cutoff $C_1=C_2=C$ on the stage-duration scale or the pair $(C_1,C_2)$ of stage-specific cutoffs. The assumptions used to identify the survival means from censored records are given in Section~\ref{sec:bj}.

For fixed treatments $a_1\in\A_1$ and $a_2\in\A_2$, let $T_1(a_1)$ and $V_2(a_1)$ be first-stage survival and the state at reassessment under first-stage treatment $a_1$. Let $T_2(a_1,a_2)$ be second-stage survival under this treatment sequence. The counterfactual action values are
\begin{gather*}
 Q_2(x,v_1,a_1,v_2,a_2)
   :=\E[T_2(a_1,a_2)\mid X=x,V_1=v_1,V_2(a_1)=v_2],\\
 Q_1(x,v_1,a_1)
   :=\E\!\left[T_1(a_1)+\max_{a_2\in\A_2}Q_2\{x,v_1,a_1,V_2(a_1),a_2\}
     \,\middle|\, X=x,V_1=v_1\right].
\end{gather*}
Since the second decision follows the observation of $V_2(a_1)$, the maximisation in $Q_1$ takes place within the expectation. Thus the value of $a_1$ averages the best second-stage mean over the states reached under that first treatment. At each decision, the optimal rule selects a maximiser of the corresponding action value.
\begin{equation}
 \begin{aligned}
 d_1^*(x,v_1)
   &\in \argmax_{a_1\in\A_1} Q_1(x,v_1,a_1),\\
 d_2^*(x,v_1,a_1,v_2)
   &\in \argmax_{a_2\in\A_2} Q_2(x,v_1,a_1,v_2,a_2).
 \end{aligned}
 \label{eq:optimalrules}
\end{equation}
Each rule breaks ties between maximisers by choosing the first in a fixed ordering of its action set. The first-stage rule $d_1^*$ uses $(X,V_1)$. The second-stage rule $d_2^*$ also uses the first treatment and the reassessment state it produces. The two rules form the regime $d^*=(d_1^*,d_2^*)$.

\begin{figure}[!htb]
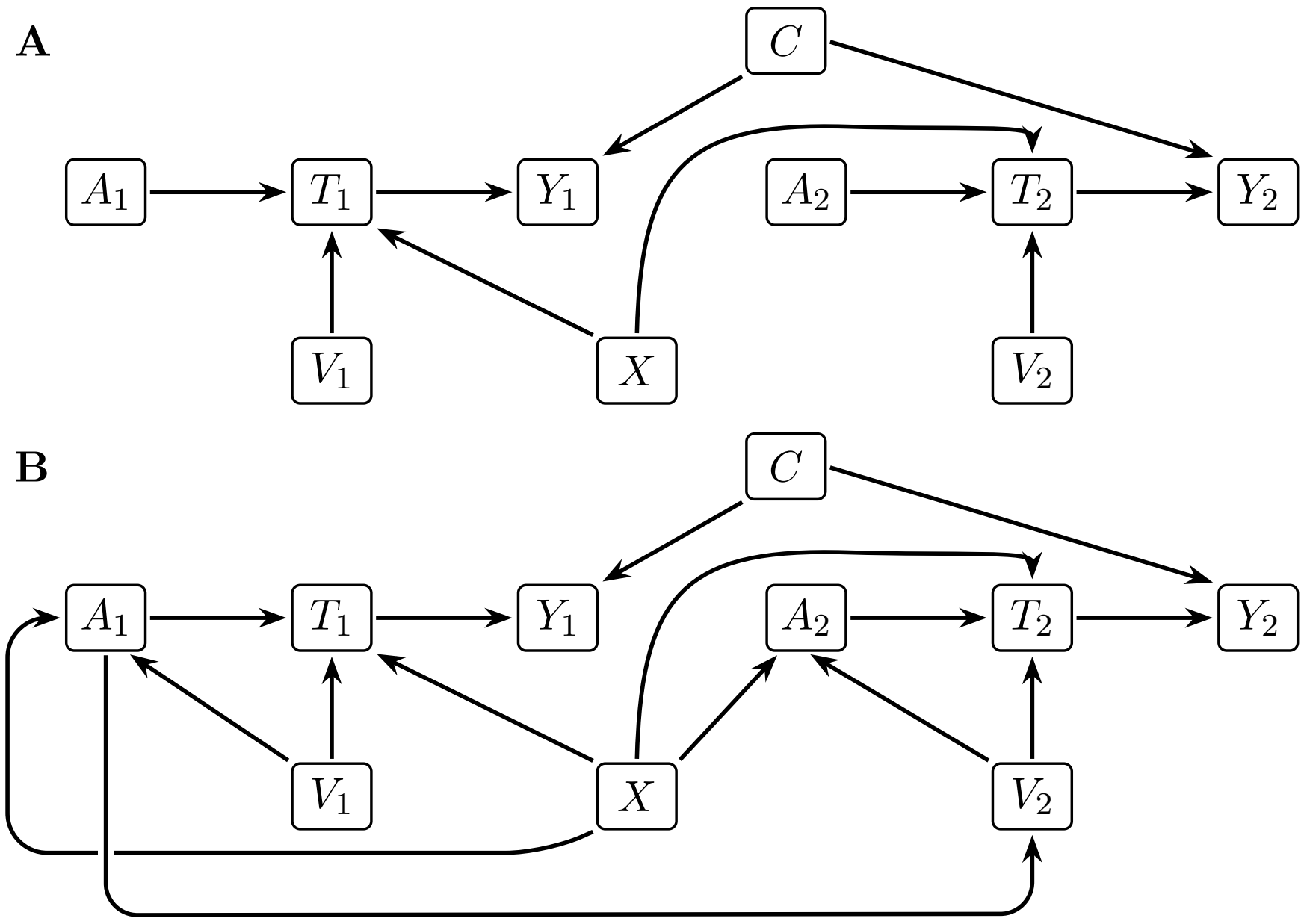

  \centering
  \BJQTrialDAG\par\medskip
  \BJQObservationalDAG
  \caption{Directed acyclic graphs for two-stage treatment and observation. Panel A depicts a two-stage clinical trial with unstratified randomisation at each decision. Panel B depicts an observational study and adds $X\to A_1$, $X\to A_2$, $V_1\to A_1$, $V_2\to A_2$ and $A_1\to V_2$.}
  \label{fig:dag}
\end{figure}

Figure~\ref{fig:dag} represents two treatment settings. In each panel, the parents of the treatment nodes determine the measured variables relevant to treatment selection. The path from $A_1$ through $V_2$ to $T_2$ in panel B permits the expected survival under optimal second-stage treatment to depend on the first action.

The trial graph in Figure~\ref{fig:dag}A represents unstratified randomisation at both decisions. Assignment probabilities are constant across measured histories. At the second decision, the same probabilities apply after every first treatment. Panel A depicts a trial in which the first treatment has no effect on the reassessment state or on survival under a fixed second treatment. Section~\ref{sec:decision} gives the conditional distribution and mean restrictions used for treatment choice. The common baseline covariates $X$ can affect both underlying survival times, and $C$ can affect both recorded times. In this graph, $A_k$ denotes randomised assignment. An interpretation in terms of treatment received requires adherence or separate identification assumptions for receipt.

In the observational graph in Figure~\ref{fig:dag}B, the four arrows into the treatment nodes represent assignment based on measured history. The arrow $A_1\to V_2$ permits the initial treatment to affect the reassessment state. For instance, disease severity after the initial treatment can influence both the next clinical decision and the patient's subsequent survival.

In both panels, we assume that the graphs account for the common causes of the variables shown. We separately assume that the factual full-data laws and the single-world counterfactual laws satisfy the global Markov property for their respective DAGs and SWIGs. Under these assumptions, d-separation in the SWIGs gives the conditional exchangeability relations for treatment assignment.

\section{Identifying stage-specific mean survival}
\label{sec:identification}

To identify a regime's expected total survival from observed data, we first specify the survival times and reassessment state under its treatment assignments. We assume well-defined interventions and no interference between individuals. The measured variables take values in standard Borel spaces, and the treatment rules are measurable. We use regular conditional laws and versions of conditional means. The assumptions and identities hold almost surely on the histories reached by the actions under consideration.

Under a regime $d=(d_1,d_2)$, the assigned actions and the resulting stage survival times are
\begin{align*}
 A_1^d&=d_1(X,V_1),&
 T_1^d&=T_1(A_1^d),\\
 A_2^d&=d_2\{X,V_1,A_1^d,V_2(A_1^d)\},&
 T_2^d&=T_2(A_1^d,A_2^d).
\end{align*}
Here $V_2(A_1^d)$ is the reassessment state under the first treatment assigned by $d$. The second-stage rule is evaluated at this state. An optimal regime maximises expected total survival.
\[
 d^*\in\argmax_d\E[T_1^d+T_2^d].
\]
We assume $\E[T_1(a_1)+T_2(a_1,a_2)]<\infty$ for every fixed treatment pair. Because the stage times are nonnegative, $T_1^d+T_2^d$ is bounded by the sum of the potential totals over all fixed treatment pairs. The sum has finite mean by the assumption and finiteness of the action sets. Identification of the regime value uses the following assumptions.

\begin{assumption}[Consistency]
\label{ass:consistency}
If $A_1=a_1$, then $V_2=V_2(a_1)$, $T_1=T_1(a_1)$ and $A_2=A_2(a_1)$, where $A_2(a_1)$ is the natural second assignment after setting the first action to $a_1$. If $(A_1,A_2)=(a_1, a_2)$, then $T_2=T_2(a_1, a_2)$.
\end{assumption}

\begin{assumption}[Conditional exchangeability]
\label{ass:exchange}
For each fixed pair $(a_1, a_2)$,
\begin{align}
 (T_1(a_1),V_2(a_1),T_2(a_1, a_2)) &\indep A_1\mid X,V_1, \label{eq:exch1}\\
 T_2(a_1, a_2) &\indep A_2\mid X,V_1,V_2
 \quad\text{in the stratum }A_1=a_1. \label{eq:exch2}
\end{align}
\end{assumption}

\begin{assumption}[Treatment positivity]
\label{ass:positivity}
For almost every $(x,v_1)$ in the target baseline population and every $a_1\in\A_1$, we require
\[
 \Prob\left[A_1=a_1\mid X=x,V_1=v_1\right]>0.
\]
For each such $(x,v_1,a_1)$ and almost every $v_2$ under the conditional law of $V_2(a_1)$ given $(X,V_1)=(x,v_1)$, we require for every $a_2\in\A_2$ that
\[
 \Prob\left[A_2=a_2\mid X=x,V_1=v_1,A_1=a_1,V_2=v_2\right]>0.
\]
\end{assumption}

\begin{figure}[!htb]
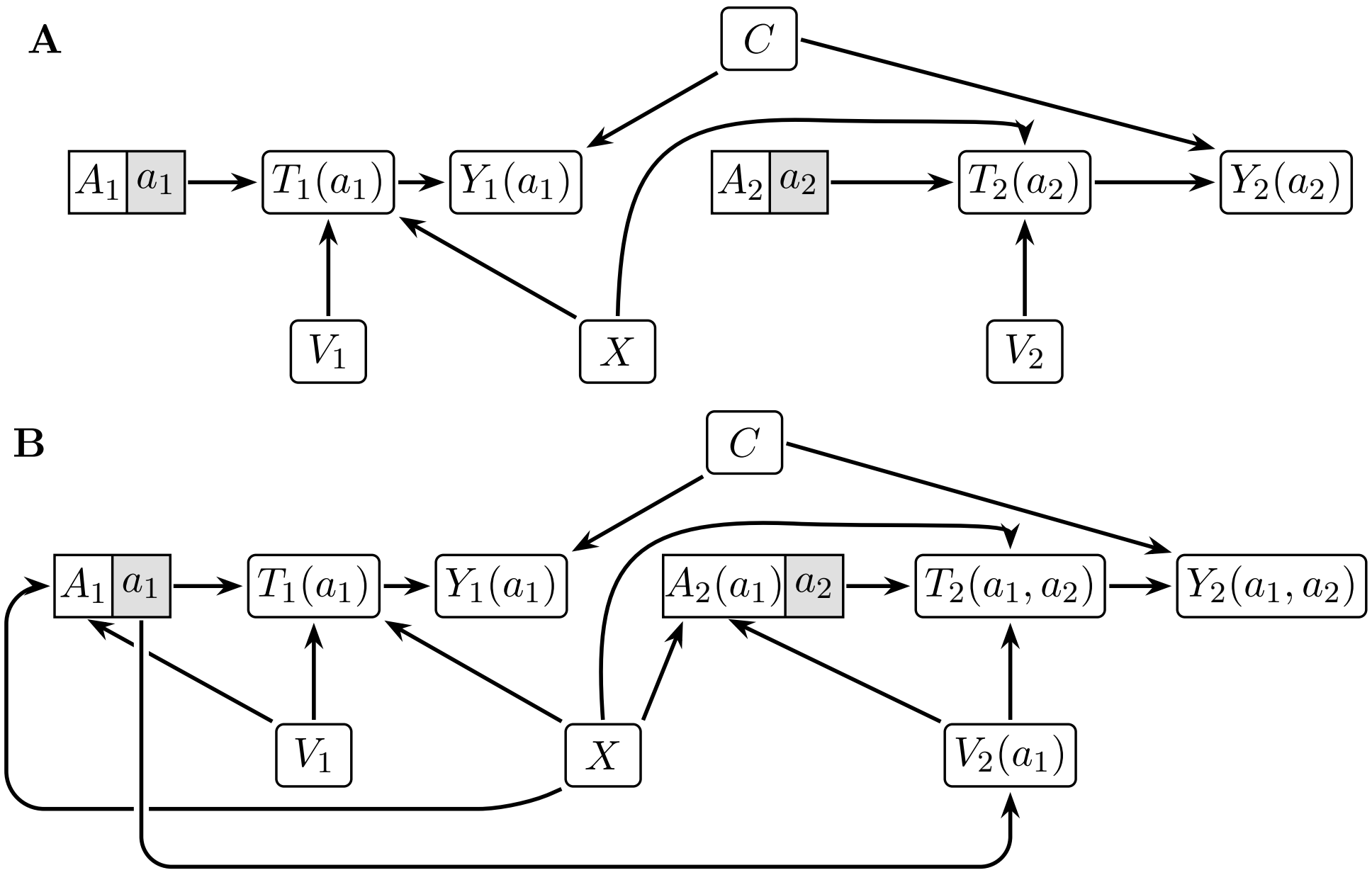

  \centering
  \BJQTrialSWIG\par\medskip
  \BJQObservationalSWIG
  \caption{Single-world intervention graphs for fixed first- and second-stage actions $a_1$ and $a_2$. Panel A represents the randomised clinical trial and panel B the observational study. Each split treatment node has a natural random component on the left and a shaded fixed component on the right.}
  \label{fig:swig}
\end{figure}

We use single-world intervention graphs (SWIGs) to examine which paths must be blocked for conditional exchangeability under fixed treatment assignments \citep{hernanrobins2020}. In Figure~\ref{fig:swig}, the natural component of each treatment node retains the incoming arrows, and the fixed component retains the outgoing arrows. A counterfactual variable is indexed by the fixed actions that reach it along directed paths. The observational SWIG shows that $V_2(a_1)$ can affect the natural second assignment $A_2(a_1)$. Under the intervention, the fixed value $a_2$ determines the second treatment.

In the observational SWIG, every path from the natural assignment $A_1$ to $T_1(a_1)$, $V_2(a_1)$ or $T_2(a_1,a_2)$ begins with $A_1\leftarrow X$ or $A_1\leftarrow V_1$. The adjacent parent is a noncollider on such a path. Conditioning on $(X,V_1)$ blocks these paths and gives \eqref{eq:exch1}. At the second decision, the only arrows into the natural assignment $A_2(a_1)$ are those from $X$ and $V_2(a_1)$, and the natural node has no outgoing arrows. Conditioning on these parents and the earlier measured history gives
\[
 T_2(a_1,a_2)\indep A_2(a_1)\mid X,V_1,A_1,V_2(a_1).
\]
Restricting to the stratum $A_1=a_1$ and substituting $A_2(a_1)=A_2$ and $V_2(a_1)=V_2$ by consistency gives \eqref{eq:exch2} \citep{hernanrobins2020}.

In the clinical trial SWIG, the natural assignment nodes $A_1$ and $A_2$ are isolated, which gives the separations underlying \eqref{eq:exch1} and \eqref{eq:exch2}. In trials with assignment probabilities that depend on the measured history, randomisation within that history can support the corresponding conditional exchangeability assumptions \citep{lavori2000,murphy2005}.

Each first action indexes a mean first-stage survival time and a distribution of the reassessment state at which the second decision is made. Identification of the full treatment value begins with these two quantities. Let the first-stage regression in the factual full-data law be
\begin{equation}
 m_1(x,v_1,a_1)=\E[T_1\mid X=x,V_1=v_1,A_1=a_1].
 \label{eq:regressions}
\end{equation}
Let $F_{a_1,x,v_1}$ be the conditional law of $V_2(a_1)$ given $X=x,V_1=v_1$. For every measurable set $D$ of reassessment states, the mean survival and state probability under the fixed action $a_1$ are identified from the factual full-data law as follows.
\begin{align}
 \E[T_1(a_1)\mid X=x,V_1=v_1]
   &= \E[T_1(a_1)\mid X=x,V_1=v_1,A_1=a_1]\nonumber\\
   &= \E[T_1\mid X=x,V_1=v_1,A_1=a_1]\nonumber\\
   &=m_1(x,v_1,a_1), \label{eq:m1id}\\
 F_{a_1,x,v_1}(D)
   &=\Prob\left[V_2(a_1)\in D\mid X=x,V_1=v_1\right]\nonumber\\
   &=\Prob\left[V_2(a_1)\in D\mid X=x,V_1=v_1,A_1=a_1\right]\nonumber\\
   &=\Prob\left[V_2\in D\mid X=x,V_1=v_1,A_1=a_1\right]. \label{eq:stateid}
\end{align}
The first equality in \eqref{eq:stateid} defines $F_{a_1,x,v_1}(D)$. First-stage conditional exchangeability in \eqref{eq:exch1} permits conditioning further on $A_1=a_1$ in \eqref{eq:m1id} and \eqref{eq:stateid}. Within that arm, consistency permits replacing $T_1(a_1)$ by $T_1$ and $V_2(a_1)$ by $V_2$. The full-data conditional mean of $T_1$ is $m_1$ by \eqref{eq:regressions}.

At the second decision, the target is the mean survival $Q_2$ under a candidate second action at the state reached under $a_1$. Applying conditional exchangeability and consistency in the order of the decisions identifies $Q_2$ in terms of factual full-data survival.
\begin{align}
 &Q_2(x,v_1,a_1,v_2,a_2) \nonumber\\
 &\quad=\E[T_2(a_1,a_2)\mid X=x,V_1=v_1,V_2(a_1)=v_2] \nonumber\\
 &\quad=\E[T_2(a_1, a_2)\mid X=x,V_1=v_1,A_1=a_1,V_2(a_1)=v_2] \nonumber\\
 &\quad=\E[T_2(a_1, a_2)\mid X=x,V_1=v_1,A_1=a_1,V_2=v_2] \nonumber\\
 &\quad=\E[T_2(a_1, a_2)\mid X=x,V_1=v_1,A_1=a_1,V_2=v_2,A_2=a_2] \nonumber\\
 &\quad=\E[T_2\mid X=x,V_1=v_1,A_1=a_1,V_2=v_2,A_2=a_2]. \label{eq:stage2id}
\end{align}
Within a baseline stratum $(X,V_1)=(x,v_1)$, first-stage conditional exchangeability in \eqref{eq:exch1} equates the joint law of $(V_2(a_1),T_2(a_1,a_2))$ in the $A_1=a_1$ arm with its joint law in the entire stratum. In \eqref{eq:stage2id}, conditioning both joint laws on the reassessment state gives the same state-specific mean for $F_{a_1,x,v_1}$-almost every $v_2$. Consistency then gives $V_2(a_1)=V_2$ within that arm. Second-stage conditional exchangeability in \eqref{eq:exch2} permits conditioning on $A_2=a_2$. Under consistency, the potential survival $T_2(a_1,a_2)$ in the arm $(A_1,A_2)=(a_1,a_2)$ equals $T_2$. Treatment positivity ensures that the full-data conditional mean is defined on the histories reached by the intervention. Section~\ref{sec:bj} addresses its recovery from censored records.

\section{When first-stage mean survival suffices for treatment choice}
\label{sec:decision}

The value of an initial treatment consists of mean first-stage survival and expected survival under optimal second-stage treatment. The first-stage comparison depends on how both components vary across initial treatments.

\begin{proposition}[Optimal continuation and the first-stage contrast]
\label{prop:bellman}
Under Assumptions~\ref{ass:consistency}--\ref{ass:positivity}, write
\begin{align*}
 G(x,v_1,a_1,v_2)&=\max_{a_2\in\A_2}Q_2(x,v_1,a_1,v_2,a_2),\\
 B(x,v_1,a_1)&=\int G(x,v_1,a_1,v_2)\,dF_{a_1,x,v_1}(v_2).
\end{align*}
Here $G$ is the best expected second-stage survival at a given state, and $B$ averages it over the states reached under the first treatment. The action value $Q_1$ equals the largest conditional mean total survival over second-stage rules when stage~1 is set to $a_1$. Its full-data representation is
\begin{align*}
 Q_1(x,v_1,a_1)&=m_1(x,v_1,a_1)+B(x,v_1,a_1)\\
 &=\E[T_1+G(X,V_1,A_1,V_2)\mid X=x,V_1=v_1,A_1=a_1].
\end{align*}
The first-stage rule $d_1^*$ in \eqref{eq:optimalrules} maximises $Q_1(x,v_1,a_1)$ over $a_1\in\A_1$. At fixed $(x,v_1)$, all pairwise contrasts in $Q_1$ equal the corresponding contrasts in $m_1$ if and only if $B(x,v_1,a_1)$ is constant across first-stage actions.
\end{proposition}

\begin{proof}
For any second-stage rule $d_2$, the conditional mean total survival after setting stage~1 to $a_1$ is
\begin{align}
 &\E\bigl[T_1(a_1)+T_2\{a_1,d_2(X,V_1,a_1,V_2(a_1))\}\mid X=x,V_1=v_1\bigr] \nonumber\\
 &\qquad=m_1(x,v_1,a_1)
   +\int Q_2\{x,v_1,a_1,v_2,d_2(x,v_1,a_1,v_2)\}\,dF_{a_1,x,v_1}(v_2).
 \label{eq:rulevalue}
\end{align}
By linearity of conditional expectation, the mean total is the sum of the two stage means. The first-stage term follows from \eqref{eq:m1id}. For the second-stage term, the rule $d_2$ determines which potential survival time contributes at each reassessment state.
\[
 \sum_{a_2\in\A_2}\ind{d_2(X,V_1,a_1,V_2(a_1))=a_2}\,T_2(a_1, a_2).
\]
Given $(X,V_1)=(x,v_1)$ and $V_2(a_1)=v_2$, the indicators are fixed and can be taken outside the conditional expectations. Exactly one indicator is one, so the sum evaluates $Q_2$ at the action selected by $d_2$.
\begin{align*}
 &\E[T_2\{a_1,d_2(X,V_1,a_1,V_2(a_1))\}\mid X=x,V_1=v_1,V_2(a_1)=v_2]\\
 &\qquad=\sum_{a_2\in\A_2}\ind{d_2(x,v_1,a_1,v_2)=a_2}
       \E[T_2(a_1, a_2)\mid X=x,V_1=v_1,V_2(a_1)=v_2]\\
 &\qquad=\sum_{a_2\in\A_2}\ind{d_2(x,v_1,a_1,v_2)=a_2}Q_2(x,v_1,a_1,v_2,a_2)\\
 &\qquad=Q_2\{x,v_1,a_1,v_2,d_2(x,v_1,a_1,v_2)\}.
\end{align*}
Integrating the action value $Q_2\{x,v_1,a_1,v_2,d_2(x,v_1,a_1,v_2)\}$ over $F_{a_1,x,v_1}$ gives the mean second-stage survival in \eqref{eq:rulevalue}. Each second-stage rule yields a state-specific action value at most $G(x,v_1,a_1,v_2)$. The rule $d_2^*$ in \eqref{eq:optimalrules} attains $G$ at almost every state reached under each first action. Using $d_2^*$ in \eqref{eq:rulevalue} therefore yields $Q_1(x,v_1,a_1)$. The conditional value of any regime is bounded above by $\max_{a_1\in\A_1}Q_1(X,V_1,a_1)$, which $d^*$ attains, so averaging over the baseline distribution establishes population optimality.

Equations~\eqref{eq:regressions} and~\eqref{eq:stateid} express $Q_1$ as the conditional mean of $T_1+G(X,V_1,A_1,V_2)$ within the $A_1=a_1$ group at the given baseline covariates. Equation~\eqref{eq:stage2id} identifies each second-stage mean used in $G$. Subtracting the first-stage action value for $a_1'$ from that for $a_1$ gives
\begin{align}
 Q_1(x,v_1,a_1)-Q_1(x,v_1,a_1')
  &=m_1(x,v_1,a_1)-m_1(x,v_1,a_1') \nonumber\\
  &\quad+B(x,v_1,a_1)-B(x,v_1,a_1'). \label{eq:contrast}
\end{align}
At fixed $(x,v_1)$, the $Q_1$ and $m_1$ contrasts for the pair $(a_1,a_1')$ in \eqref{eq:contrast} are equal if and only if $B(x,v_1,a_1)-B(x,v_1,a_1')=0$. Equality for every pair $a_1,a_1'\in\A_1$ is therefore equivalent to $B(x,v_1,a_1)$ being constant across first-stage actions.
\end{proof}

The maximum in $G$ is taken separately at each state because $V_2$ is observed before $A_2$ is chosen. A fixed sequence $(a_1,a_2)$ has expected second-stage survival $\int Q_2(x,v_1,a_1,v_2,a_2)\,dF_{a_1,x,v_1}(v_2)$. Averaging the statewise maximum $G$ over $F_{a_1,x,v_1}$ gives $B(x,v_1,a_1)$, which is at least as large as the best mean over fixed second actions because $Q_2(x,v_1,a_1,v_2,a_2)\leq G(x,v_1,a_1,v_2)$ for every $a_2$ and $v_2$ in the relevant support.

In both factual DAGs, the parents of $T_2$ are $X,V_2,A_2$, and $V_1,A_1$ are nondescendants. The DAGs therefore give $T_2\indep (V_1,A_1)\mid X,V_2,A_2$. Combining this graphical relation with conditional exchangeability and consistency in \eqref{eq:stage2id} gives
\begin{align*}
 Q_2(x,v_1,a_1,v_2,a_2)
   &=\E[T_2\mid X=x,V_1=v_1,A_1=a_1,V_2=v_2,A_2=a_2]\\
   &=\E[T_2\mid X=x,V_2=v_2,A_2=a_2].
\end{align*}
By treatment positivity and \eqref{eq:stateid}, these equalities hold for almost every baseline stratum and $F_{a_1,x,v_1}$-almost every state reached under each first action. Since the same finite action set $\A_2$ applies on these histories, the maximum is
\[
 G(x,v_1,a_1,v_2)
   =g(x,v_2)
   :=\max_{a_2\in\A_2}\E[T_2\mid X=x,V_2=v_2,A_2=a_2].
\]

\subsection{The trial graph}

\begin{theorem}[First-stage simplification under the clinical trial graph]
\label{thm:trial}
Under the clinical trial graph (Figure~\ref{fig:dag}A) and the assumptions of Proposition~\ref{prop:bellman}, the continuation value $B(x,v_1,a_1)$ is constant across first actions. The optimal first-stage actions are
\[
 \argmax_{a_1\in\A_1} m_1(x,v_1,a_1).
\]
The contrasts in first-stage survival and in optimal total survival agree for every pair of first-stage actions.
\end{theorem}

\begin{proof}
In Figure~\ref{fig:dag}A, $A_1$ and $V_2$ are d-separated given $(X,V_1)$. First-stage conditional exchangeability and consistency give the first equality below by \eqref{eq:stateid}. The resulting graphical relation $V_2\indep A_1\mid X,V_1$ gives the second.
\begin{align*}
 F_{a_1,x,v_1}(D)
   &=\Prob\left[V_2\in D\mid X=x,V_1=v_1,A_1=a_1\right]\\
   &=\Prob\left[V_2\in D\mid X=x,V_1=v_1\right].
\end{align*}
Thus the reassessment-state law is common across first actions. The identified $Q_2$ and the common action set give the same statewise maximum $g(x,v_2)$ for each first action on the support of this law. It follows that
\[
 B(x,v_1,a_1)=\int g(x,v_2)\,dF_{V_2\mid X=x,V_1=v_1}(v_2)
   =: B_{\mathrm{tr}}(x,v_1).
\]
Substituting the common value into \eqref{eq:contrast} gives equal contrasts for every pair of first actions. The same actions therefore maximise $Q_1$ and $m_1$.
\end{proof}

Sequential randomisation supports the conditional exchangeability used in the proof. Equality of the reassessment-state laws uses the additional graph restriction on the effect of the initial treatment on reassessment.

At fixed $(x,v_1)$, each initial treatment contributes the same continuation value $B_{\mathrm{tr}}(x,v_1)$. The maximum of $Q_1$ is therefore the maximum of $m_1$ plus this common value. The expected total survival under the optimal regime is obtained by averaging the conditional maximum over the baseline population.
\[
 \E\!\left[\max_{a_1\in\A_1}m_1(X,V_1,a_1)+B_{\mathrm{tr}}(X,V_1)\right].
\]
At the second decision, the optimal rule still maximises $Q_2$ at the patient's state. A protocol with treatment options that depend on the first action can yield different second-stage maxima. Even with a common menu and invariant second-stage potential survival times, a prespecified rule that uses the first action can produce different continuation means.

\subsection{The observational graph}

In Figure~\ref{fig:dag}B, the state $V_2$ can influence both second-stage treatment assignment and subsequent survival. The path $a_1\to V_2(a_1)\to T_2(a_1,a_2)$ in the observational SWIG permits the first treatment to affect second-stage survival through reassessment. The reduced terminal mean still gives the same function $g(x,v_2)$ at a given state, while the law $F_{a_1,x,v_1}$ can vary across first treatments. Substituting $g$ into each continuation value and subtracting the integrals gives
\begin{align}
 &B(x,v_1,a_1)-B(x,v_1,a_1')\nonumber\\
 &\qquad=\int g(x,v_2)\{dF_{a_1,x,v_1}(v_2)-dF_{a_1',x,v_1}(v_2)\}.
 \label{eq:mediated}
\end{align}
Equation~\eqref{eq:mediated} averages the same state-specific value $g(x,v_2)$ over $F_{a_1,x,v_1}$ and $F_{a_1',x,v_1}$, respectively. Equality of the two state distributions makes $B(x,v_1,a_1)-B(x,v_1,a_1')$ zero. Treatment positivity applies to the second-stage options at the states reached under each first action, and the state supports may differ across arms.

The continuation contrast can vanish even when the state distributions differ, for example if $g(x,v_2)$ is constant over the states reached under either action. A sufficiently large first-stage survival advantage can also determine the optimal first action when the continuation means differ. At fixed $(x,v_1)$, the unique maximiser $a_1^\circ$ of $m_1$ remains uniquely optimal whenever
\[
 m_1(x,v_1,a_1^\circ)-m_1(x,v_1,a_1)>B(x,v_1,a_1)-B(x,v_1,a_1^\circ)
 \quad\text{for all } a_1\ne a_1^\circ.
\]
The inequality gives $Q_1(x,v_1,a_1^\circ)>Q_1(x,v_1,a_1)$ for every competing action $a_1$. For the $Q_1$ and $m_1$ contrasts to be equal for every pair, \eqref{eq:contrast} requires equal continuation values across all first actions.

\subsection{Why use propensity scores in observational studies?}
\label{sec:propensity}

In the observational graph, variables that influence treatment assignment can also affect survival. At the first decision, these dependencies are represented by $A_1\leftarrow X\to T_1$ and $A_1\leftarrow V_1\to T_1$. At the second decision, the corresponding paths are $A_2\leftarrow X\to T_2$ and $A_2\leftarrow V_2\to T_2$. This selection process motivates a comparison of the observed mean in the $A_1=a_1$ arm with the intervention mean in the full target population. By iterated expectation,
\begin{align}
 \E[T_1\mid A_1=a_1]
   &=\E\!\left[\E[T_1\mid X,V_1,A_1=a_1]\mid A_1=a_1\right]\nonumber\\
   &=\int m_1(x,v_1,a_1)\,dF_{X,V_1\mid A_1=a_1}(x,v_1), \label{eq:crude1}\\
 \E[T_1(a_1)]
   &=\E\!\left[\E[T_1(a_1)\mid X,V_1]\right]\nonumber\\
   &=\int m_1(x,v_1,a_1)\,dF_{X,V_1}(x,v_1). \label{eq:target1}
\end{align}
In \eqref{eq:crude1}, the inner mean is $m_1$ by \eqref{eq:regressions}, and the outer mean uses the baseline distribution among patients who received $a_1$. In \eqref{eq:target1}, conditional exchangeability and consistency identify the inner mean as the same $m_1$ by \eqref{eq:m1id}. The outer mean in \eqref{eq:target1} averages over the baseline distribution of the full target population.

At the second decision, the reassessment state $V_2$ is a time-varying covariate that may affect both treatment assignment and subsequent survival \citep{robins2000,moodie2012}. Under conditional exchangeability, the second-treatment comparison conditions on $V_2$ and the earlier measured history. The first-stage value then averages over the reassessment-state distribution induced by the first action. Propensity scores describe the treatment assignment at each decision given the information available at that point.
\begin{align*}
 e_1(a_1\mid X,V_1)&=\Prob\left[A_1=a_1\mid X,V_1\right],\\
 e_2(a_2\mid X,V_1,A_1,V_2)&=\Prob\left[A_2=a_2\mid X,V_1,A_1,V_2\right].
\end{align*}
The trial protocol supplies these probabilities. In an observational study they are generally unknown and must be estimated for weighting. The treatment assignments in Figure~\ref{fig:dag}B depend on $(X,V_1)$ at stage~1 and $(X,V_2)$ at stage~2. The propensity definitions condition on the full measured history available at each decision.

The role of the propensity score follows from its balancing property. Let $E_2$ denote the vector of probabilities $e_2(a_2\mid X,V_1,A_1,V_2)$ for $a_2\in\A_2$. For binary treatment, a single entry determines the vector. Within any fixed value of $E_2$, distinct histories have the same probability of each second treatment. Iterated conditioning gives
\begin{align*}
 e_2(a_2\mid X,V_1,A_1,V_2)
   &=\Prob\left[A_2=a_2\mid X,V_1,A_1,V_2,E_2\right],\\
 \Prob\left[A_2=a_2\mid E_2\right]
   &=\E\!\left[e_2(a_2\mid X,V_1,A_1,V_2)\mid E_2\right]\\
   &=e_2(a_2\mid X,V_1,A_1,V_2).
\end{align*}
The first equality uses that $E_2$ is a function of the measured history. The next equality uses iterated expectation, and the last uses that $e_2(a_2\mid X,V_1,A_1,V_2)$ is the $a_2$ entry of $E_2$.
Thus $A_2\indep (X,V_1,A_1,V_2)\mid E_2$. This extends the binary-treatment balancing property of Rosenbaum and Rubin to the vector of second-stage assignment probabilities \citep{rosenbaum1983}. At stage~1 the same argument balances $(X,V_1)$ conditional on the vector of first-stage scores.

To extend the balancing property to potential survival, we use conditional exchangeability. Work within the $A_1=a_1$ stratum. For a fixed pair $(a_1,a_2)$ and any possible observed second assignment $\tilde a_2\in\A_2$, iterated conditioning gives
\begin{align*}
 \Prob\left[A_2=\tilde a_2\mid T_2(a_1, a_2),E_2\right]
   &=\E\!\left[\Prob\left[A_2=\tilde a_2\mid T_2(a_1, a_2),X,V_1,V_2\right]
                  \mid T_2(a_1, a_2),E_2\right]\\
   &=\E\!\left[e_2(\tilde a_2\mid X,V_1,a_1,V_2)\mid T_2(a_1, a_2),E_2\right]\\
   &=\Prob\left[A_2=\tilde a_2\mid E_2\right].
\end{align*}
Within the $A_1=a_1$ stratum, conditional exchangeability in \eqref{eq:exch2} reduces the treatment probability given $T_2(a_1,a_2)$ and $(X,V_1,V_2)$ to $e_2(\tilde a_2\mid X,V_1,a_1,V_2)$. This probability is the $\tilde a_2$ entry of $E_2$, so averaging it conditional on $T_2(a_1,a_2)$ and $E_2$ gives the entry itself. By the balancing-score identity, it equals $\Prob\left[A_2=\tilde a_2\mid E_2\right]$ within the stratum. At stage~1, the same argument uses \eqref{eq:exch1} and the score vector computed from $(X,V_1)$ to balance $(T_1(a_1),V_2(a_1),T_2(a_1,a_2))$. Patients with equal assignment probabilities may benefit from different treatments, so the optimal second-stage rule can still use the full measured history $(X,V_1,A_1,V_2)$.

Inverse probability weighting recovers the intervention mean in \eqref{eq:target1}. At fixed $(x,v_1)$, the numerator contributes only in the $A_1=a_1$ arm, so its conditional mean is the probability of that arm times its mean survival. Dividing by the fixed propensity gives
\begin{align*}
 &\E\!\left[
   \frac{\ind{A_1=a_1}T_1}{e_1(a_1\mid X,V_1)}
   \,\middle|\, X=x,V_1=v_1
 \right]\\
 &\qquad=\frac{e_1(a_1\mid x,v_1)\,m_1(x,v_1,a_1)}
                 {e_1(a_1\mid x,v_1)}
  =m_1(x,v_1,a_1).
\end{align*}
Averaging over the full baseline distribution then gives
\begin{equation}
 \E\!\left[\frac{\ind{A_1=a_1}T_1}{e_1(a_1\mid X,V_1)}\right]
     =\int m_1(x,v_1,a_1)\,dF_{X,V_1}(x,v_1)=\E[T_1(a_1)].
 \label{eq:ipwstageone}
\end{equation}
At stage~2, condition first on $A_2$ as well as the measured history. Equation~\eqref{eq:stage2id} gives the conditional mean in each second-treatment arm. Averaging over $A_2$ with the observed assignment probabilities gives
\[
 \E[T_2\mid X=x,V_1=v_1,A_1=a_1,V_2=v_2]
   =\sum_{a_2\in\A_2}e_2(a_2\mid x,v_1,a_1,v_2)Q_2(x,v_1,a_1,v_2,a_2).
\]
To evaluate survival under $d=(d_1,d_2)$, the indicators select records whose treatments agree with $d$ through the stage being evaluated. The weights divide by the product of the corresponding assignment probabilities, each evaluated using the history available at that decision.
\[
 W_1^d=\frac{\ind{A_1=d_1(X,V_1)}}{e_1(A_1\mid X,V_1)},\qquad
 W_2^d=W_1^d\,\frac{\ind{A_2=d_2(X,V_1,A_1,V_2)}}{e_2(A_2\mid X,V_1,A_1,V_2)}.
\]
The full-data policy value has the equivalent representation \citep{murphy2001}
\begin{equation}
 \E[T_1^d+T_2^d]=\E[W_1^d T_1+W_2^d T_2].
 \label{eq:ipwvalue}
\end{equation}
For the first-stage contribution to \eqref{eq:ipwvalue}, conditioning on $(X,V_1)=(x,v_1)$ and cancelling the first-stage propensity as in \eqref{eq:ipwstageone} gives
\[
 \E[W_1^d T_1\mid X=x,V_1=v_1]=m_1\{x,v_1,d_1(x,v_1)\}.
\]
The second-stage contribution to \eqref{eq:ipwvalue} uses records whose assignments follow both treatment rules. To see which reassessment states $W_2^d$ averages over, factor the observed joint law of $(X,V_1,A_1,V_2,A_2)$ in the order the variables are recorded. Equation~\eqref{eq:stateid} gives $F_{a_1,x,v_1}$ as the conditional law of $V_2$ given $(X,V_1,A_1)=(x,v_1,a_1)$, so the joint law is
\begin{equation}
 \begin{aligned}
 &\Prob\left[X\in dx,V_1\in dv_1,A_1=a_1,V_2\in dv_2,A_2=a_2\right]\\
 &\quad=dF_{X,V_1}(x,v_1)\ e_1(a_1\mid x,v_1)\
         dF_{a_1,x,v_1}(v_2)\ e_2(a_2\mid x,v_1,a_1,v_2).
 \end{aligned}
 \label{eq:pathlaw}
\end{equation}
Write $a_1^d=d_1(x,v_1)$. The indicators in $W_2^d$ select histories with $a_1=a_1^d$ and $a_2=d_2(x,v_1,a_1^d,v_2)$. On these histories, the two inverse propensities cancel the corresponding assignment probabilities in \eqref{eq:pathlaw}. By \eqref{eq:stage2id}, the conditional mean of $T_2$ on each selected history is the $Q_2$ value of the action prescribed by $d_2$. At fixed $(x,v_1)$, the weighted mean averages that value over $F_{a_1^d,x,v_1}$, the reassessment-state distribution induced by $a_1^d$.
\[
 \E[W_2^d T_2\mid X=x,V_1=v_1]
   =\int Q_2\{x,v_1,a_1^d,v_2,d_2(x,v_1,a_1^d,v_2)\}\,dF_{a_1^d,x,v_1}(v_2).
\]
The integral is $\E[T_2^d\mid X=x,V_1=v_1]$ by \eqref{eq:rulevalue} with $a_1=d_1(x,v_1)$. The corresponding first-stage mean $m_1\{x,v_1,d_1(x,v_1)\}$ is $\E[T_1^d\mid X=x,V_1=v_1]$ by \eqref{eq:m1id}. Averaging both conditional means over the baseline law $F_{X,V_1}$ yields \eqref{eq:ipwvalue}. Treatment positivity ensures that the propensities in the denominators are positive on the histories needed to evaluate $d$.

For the optimal continuation $B(x,v_1,a_1)$ after a fixed first action, $G$ already maximises $Q_2$ at each reassessment state. Averaging $G$ over the states reached under $a_1$ therefore requires only the first-stage weight.
\begin{equation}
 B(x,v_1,a_1)=
 \E\!\left[
  \frac{\ind{A_1=a_1}}{e_1(a_1\mid X,V_1)}G(X,V_1,A_1,V_2)
   \,\middle|\, X=x,V_1=v_1
 \right].
 \label{eq:ipwcont}
\end{equation}
In \eqref{eq:ipwcont}, the first-stage weight selects the $A_1=a_1$ arm and cancels its assignment probability. The resulting mean of $G$ uses the state distribution $F_{a_1,x,v_1}$ for that arm, so the calculation also applies when the state supports differ across first-treatment arms. Sequential outcome regression uses the same arm-specific distribution.

\section{Two analytical examples}
\label{sec:examples}

We consider two outcome models under a common treatment assignment and reassessment process. The models differ in the relation between the reassessment state and expected survival under optimal second-stage treatment. For both models, the treatments at each stage are binary and $X$ and $V_1$ are independent Bernoulli variables with success probability one half. Treatment assignment is based on independent draws with the following probabilities of treatment~1.
\begin{align*}
 e_1(1\mid x,v_1)&=0.2+0.2x+0.2v_1,\\
 e_2(1\mid x,v_1,a_1,v_2)&=0.2+0.2x+0.2v_2.
\end{align*}
Every treatment has positive probability in every stratum. Under each first action, the conditional probability of reaching state~1 is
\[
 \Prob\left[V_2(a_1)=1\mid X=x,V_1=v_1\right]=0.2+0.6a_1.
\]
The assignment draws are independent of the potential states and survival times given the history used for each draw. Both examples use uncensored survival times. The calculations use the conditional survival means and the reassessment-state law under each first action.

Averaging $e_1(1\mid X,V_1)$ over the baseline population gives $\Prob\left[A_1=1\right]=0.2+0.2/2+0.2/2=0.4$. At $X=1$, averaging over $V_1$ gives a treatment probability of $0.5$, so $\Prob\left[X=1,A_1=1\right]=0.5\times0.5=0.25$. Dividing the joint probabilities by the corresponding treatment-arm probabilities gives
\begin{align*}
 \Prob\left[X=1\mid A_1=1\right]&=0.25/0.4=5/8,\\
 \Prob\left[X=1\mid A_1=0\right]&=(0.5-0.25)/(1-0.4)=5/12.
\end{align*}
Inverse probability weighting gives
\begin{align*}
 \E\!\left[\frac{\ind{A_1=a_1}X}{e_1(a_1\mid X,V_1)}\right]&=\E[X]=1/2,\\
 \E\!\left[\frac{\ind{A_1=a_1}V_2}{e_1(a_1\mid X,V_1)}\right]
   &=\E[V_2(a_1)]=0.2+0.6a_1.
\end{align*}
For the weighted baseline mean, conditioning on $(X,V_1)$ cancels $e_1(a_1\mid X,V_1)$ and leaves $X$. For the weighted reassessment mean, conditioning on $(X,V_1)$ and cancelling the propensity leaves $\E[V_2\mid X,V_1,A_1=a_1]$. By \eqref{eq:stateid}, averaging over $(X,V_1)$ gives $\E[V_2(a_1)]$. Weighting therefore recovers the common baseline mean and the distinct reassessment-state means.

\subsection{A reversal of the first-stage decision}

Set the conditional mean of $T_1(a_1)$ given $(X,V_1)=(x,v_1)$ to $2+x+v_1-a_1$. Set $Q_2(x,v_1,a_1,v_2,a_2)=1+x+3v_2+a_2$. These means give an immediate difference of $-1$ for action~1 versus action~0 and a second-stage maximum at $a_2=1$ for either state. Substituting $a_2=1$ and averaging $2+x+3V_2(a_1)$ over the reassessment state gives
\[
 B(x,v_1,a_1)=2+x+3(0.2+0.6a_1).
\]
The treatment-induced change in mean reassessment state is $0.8-0.2=0.6$, so the continuation difference is $3\times0.6=1.8$. Thus $Q_1(x,v_1,1)-Q_1(x,v_1,0)=-1+1.8=0.8$. First-stage survival favours action 0, while total survival under optimal continuation favours action 1. If both assignments are fairly randomised with the same joint law of potential states and survival times, the $Q_1$ contrast remains $0.8$. A first-stage effect on the reassessment state can therefore make the continuation term relevant even in a randomised clinical trial.

\subsection{A changing state with a constant optimal continuation}

The second model retains the same assignment probabilities, reassessment-state laws and first-stage survival means. The second-stage conditional mean is
\[
 Q_2(x,v_1,a_1,v_2,a_2)=2+x+\ind{a_2=v_2}.
\]
The maximiser $a_2=v_2$ can vary with the reassessment state, while the optimised mean is $3+x$ at every state. Thus $B(x,v_1,a_1)=3+x$ for both first actions, and the ranking by $Q_1$ agrees with the ranking by mean first-stage survival.

\section{Buckley--James Q-learning under right censoring}
\label{sec:bj}

With right censoring, Buckley--James imputation supplies the survival responses for the action-value regressions. Linear and boosted BJ-Q methods were formulated for sequentially randomised multistage clinical trials \citep{leekimlinear,leekimboost}. A deep-learning version uses neural networks to model nonlinear relationships among covariates, treatment and survival \citep{leekimdeep}. The extension to observational studies combines imputation with stage-specific adjustment for treatment assignment.

\subsection{Imputing right-censored survival times}

Buckley and James \citep{buckley1979} used conditional-mean replacement for censored responses in linear regression. Lee and Kim \citep{leekimlinear} apply this idea at each treatment stage, using a Kaplan--Meier estimate of the stage-specific residual distribution.

We assume that the decision variables in Section~\ref{sec:graphs} are observed and that survival and censoring are conditionally independent at each stage.
\[
 T_1\indep C_1\mid X,V_1,A_1,\qquad
 T_2\indep C_2\mid X,V_1,A_1,V_2,A_2.
\]
Within each stage-$k$ covariate and treatment stratum, we assume $\Prob\left[C_k\geq t\right]>0$ whenever $\Prob\left[T_k\geq t\right]>0$. With all probabilities conditional on this stratum, exchangeability with respect to censoring gives the event measure $\Prob\left[Y_k\in dt,\Delta_k=1\right]=\Prob\left[C_k\geq t\right]\Prob\left[T_k\in dt\right]$ and the risk-set probability $\Prob\left[Y_k\geq t\right]=\Prob\left[C_k\geq t\right]\Prob\left[T_k\geq t\right]$. Dividing cancels the censoring factor on the event-time support.
\[
 \frac{\Prob\left[Y_k\in dt,\Delta_k=1\right]}{\Prob\left[Y_k\geq t\right]}
   =\frac{\Prob\left[T_k\in dt\right]}{\Prob\left[T_k\geq t\right]}.
\]
This identifies the event-time hazard measure and hence the survival curve in the stratum. The inclusive risk set agrees with counting ties as events.

The population imputed survival times are the conditional means
\begin{align*}
 T_1^{*}&=\E[T_1\mid X,V_1,A_1,Y_1,\Delta_1],\\
 T_2^{*}&=\E[T_2\mid X,V_1,A_1,V_2,A_2,Y_2,\Delta_2].
\end{align*}
For a record with $Y_k=y$, let $s_k(t)=\Prob\left[T_k>t\right]$ within its covariate and treatment stratum. The imputation keeps observed event times and replaces censored times with the mean survival time conditional on surviving beyond $y$ in that stratum.
\begin{equation}
 T_k^{*}=
 \begin{cases}
 y, & \Delta_k=1,\\[2pt]
 \E\!\left[T_k\mid T_k>y\right]
   =y+\displaystyle\int_y^{\infty}\frac{s_k(t)}{s_k(y)}\,dt,
    & \Delta_k=0.
 \end{cases}
 \label{eq:bjimpute}
\end{equation}
Fitted survival curves give $\widehat T_1^{*}$ and $\widehat T_2^{*}$. Using a pooled residual Kaplan--Meier curve to estimate the stratum-specific tail requires an appropriate residual model. For a log-time fit, the mean is taken after transforming survival times back to the original scale. If follow-up in the population ends while survival remains positive, the unrestricted mean requires information on the unobserved tail. A fitted curve that ends with positive survival needs a tail rule to evaluate \eqref{eq:bjimpute}.

Dependent censoring and missing decision variables require separate observation assumptions. When patients can experience the terminal event before a later treatment decision, the analysis must accommodate a variable number of treatment stages \citep{goldberg2012,cho2023}.

\subsection{Regression targets in backward induction}

To identify the regression targets, we condition on the decision history and the assigned treatment at each stage. These variables form a subset of those used in the imputation. Averaging over the recorded time and censoring indicator then recovers the conditional mean of the underlying survival time by iterated expectation.
\begin{align*}
 \E[T_1^{*}\mid X,V_1,A_1]
   &=\E\!\left[\E[T_1\mid X,V_1,A_1,Y_1,\Delta_1]\mid X,V_1,A_1\right]\\
   &=\E[T_1\mid X,V_1,A_1],\\
 \E[T_2^{*}\mid X,V_1,A_1,V_2,A_2]
   &=\E[T_2\mid X,V_1,A_1,V_2,A_2].
\end{align*}
It follows from \eqref{eq:stage2id} that the regression of $T_2^{*}$ on the second-stage history and treatment targets $Q_2$. The first-stage target combines mean first-stage survival with the expected optimal continuation. We therefore add $G(X,V_1,A_1,V_2)$ to $T_1^{*}$ and obtain the conditional mean
\begin{equation}
 \begin{aligned}
 &\E[T_1^{*}+G(X,V_1,A_1,V_2)\mid X=x,V_1=v_1,A_1=a_1]\\
 &\quad=m_1(x,v_1,a_1)+\int G(x,v_1,a_1,v_2)\,dF_{a_1,x,v_1}(v_2)\\
 &\quad=Q_1(x,v_1,a_1).
 \end{aligned}
 \label{eq:bjtarget}
\end{equation}
The first equality in \eqref{eq:bjtarget} follows by taking the conditional mean of each term. Iterated expectation and \eqref{eq:regressions} give $m_1(x,v_1,a_1)$ for $T_1^{*}$. The mean of $G(x,v_1,a_1,V_2)$ given $(X,V_1,A_1)=(x,v_1,a_1)$ averages over $F_{a_1,x,v_1}$ by \eqref{eq:stateid}, which identifies the observed state distribution with that of $V_2(a_1)$ in the baseline stratum.

The second equality follows from the counterfactual definition of $Q_1$ in Section~\ref{sec:graphs}. Equation~\eqref{eq:m1id} identifies the mean of $T_1(a_1)$ in the baseline stratum as $m_1(x,v_1,a_1)$. The maximum over second-stage actions in the definition of $Q_1$ is $G(x,v_1,a_1,V_2(a_1))$, and averaging this maximum over $F_{a_1,x,v_1}$ gives the continuation integral.

Under the clinical trial graph, Theorem~\ref{thm:trial} shows that the ranking by $m_1$ determines the initial treatment choice. The first-stage regression can therefore use $\widehat T_1^{*}$ as its response, which simplifies the general BJ-Q backward recursion \citep{leekimlinear}. The resulting rule is
\begin{equation}
 \widehat d_1(x,v_1)\in\argmax_{a_1\in\A_1}\widehat m_1(x,v_1,a_1).
 \label{eq:bjtrialrule}
\end{equation}
The continuation value $B_{\mathrm{tr}}(x,v_1)$ is part of $Q_1$ and cancels in the first-stage contrast \eqref{eq:contrast}. The second-stage rule in \eqref{eq:optimalrules} maximises $Q_2$ at the realised reassessment state, and expected total survival includes $B_{\mathrm{tr}}(X,V_1)$.

\subsection{Extension to observational studies}
\label{sec:bjobservational}

In the observational graph in Figure~\ref{fig:dag}B, the first treatment may alter the distribution of reassessment states and thereby affect expected survival under optimal second-stage treatment. The first-stage contrast therefore uses the full $Q_1$ in \eqref{eq:bjtarget} unless the continuation cancels. Under conditional exchangeability, consistency and positivity, outcome regression on the full measured history also identifies these action values. Inverse probability of treatment weighting (IPTW) and propensity-score matching offer ways to use the assignment probabilities from Section~\ref{sec:propensity} in estimation. Given a fitted $\widehat Q_2$, both approaches construct the first-stage pseudo-response
\begin{equation}
 \widehat T_{1i}^{*}+
 \underbrace{\max_{a_2\in\A_2}
  \widehat Q_2(X_i,V_{1i},A_{1i},V_{2i},a_2)}_{\widehat G(X_i,V_{1i},A_{1i},V_{2i})}.
 \label{eq:bjfutureobs}
\end{equation}
Both methods average $\widehat G$ over the reassessment states reached under each candidate first action, as in \eqref{eq:bjtarget}.

\subsubsection{Inverse probability of treatment weighting}
\label{sec:bjiptw}

To see how weighting identifies the action-specific means, consider the population responses formed with the true treatment probabilities and imputed survival times.
\begin{align}
 L_2(a_2)&=\frac{\ind{A_2=a_2}T_2^{*}}{e_2(a_2\mid X,V_1,A_1,V_2)},\label{eq:bjiptw2}\\
 L_1(a_1)&=\frac{\ind{A_1=a_1}\{T_1^{*}+G(X,V_1,A_1,V_2)\}}{e_1(a_1\mid X,V_1)}.
 \label{eq:bjiptw1}
\end{align}
In \eqref{eq:bjiptw2}, averaging the numerator over $A_2$ conditional on $(X,V_1,A_1,V_2)$ yields the mean of $T_2^{*}$ in the $A_2=a_2$ arm multiplied by $e_2(a_2\mid X,V_1,A_1,V_2)$. Cancelling this propensity leaves the mean of $T_2^{*}$ given $(X,V_1,A_1,V_2)$ and $A_2=a_2$. By iterated expectation and \eqref{eq:stage2id}, this arm-specific mean equals $Q_2$. In \eqref{eq:bjiptw1}, averaging the numerator over $A_1$ given $(X,V_1)$ and dividing by $e_1(a_1\mid X,V_1)$ leaves the conditional mean of $T_1^{*}+G(X,V_1,A_1,V_2)$ in the $A_1=a_1$ arm. Equation~\eqref{eq:bjtarget} identifies that mean as $Q_1$, with $G$ averaged over $F_{a_1,x,v_1}$. The two conditional means are
\begin{align*}
 \E[L_2(a_2)\mid X=x,V_1=v_1,A_1=a_1,V_2=v_2]
   &=Q_2(x,v_1,a_1,v_2,a_2),\\
 \E[L_1(a_1)\mid X=x,V_1=v_1]&=Q_1(x,v_1,a_1).
\end{align*}
The propensity models are fitted to the observed assignments. The second-stage responses are formed using $\widehat T_2^{*}$ and $\widehat e_2$ in \eqref{eq:bjiptw2}. Regression on $(X,V_1,A_1,V_2)$ gives $\widehat Q_2$. Each first-stage response is the product of the pseudo-response in \eqref{eq:bjfutureobs} and the estimated weight in \eqref{eq:bjiptw1}. Regression on $(X,V_1)$ gives $\widehat Q_1$.

At either stage, each action-specific regression includes all records on the target histories that support the action. Records assigned a different action contribute a zero response, so the regression averages over the observed assignment. The estimated rule at each stage maximises the estimated action value. The weighted regressions build on propensity-weighted observational Q-learning \citep{moodie2012}. The population identities for $L_1(a_1)$ and $L_2(a_2)$ use the true propensities and population imputations. The identity for $L_1(a_1)$ also uses the true $G$. Consistency of the fitted regressions requires appropriate convergence of the estimated components and of the regression fits. Squared-loss fitting requires finite second moments of the weighted responses, as holds when survival times have finite second moments and treatment probabilities are bounded away from zero on the target histories.

Policy-value evaluation uses the cumulative adherence weights of Section~\ref{sec:propensity}. For a fixed regime $d$, $W_1^d$ depends on $(X,V_1,A_1)$, and $W_2^d$ depends on $(X,V_1,A_1,V_2,A_2)$. Conditional on the variables that determine it, each weight can be taken outside the inner expectation. The conditional means of $T_k^{*}$ and $T_k$ agree given those variables, so averaging the weighted means yields
\[
 \E[W_k^d T_k^{*}]=\E[W_k^d T_k],\qquad k=1,2.
\]
Equation~\eqref{eq:ipwvalue} then expresses the value of $d$ as $\E[W_1^d T_1^{*}+W_2^d T_2^{*}]$. For the contribution of $T_2^{*}$, the second-stage indicator in $W_2^d$ selects records with $A_2=d_2(X,V_1,A_1,V_2)$, and the inverse propensity reweights them.

\subsubsection{Sequential propensity-score matching}
\label{sec:bjmatching}

Stagewise matching has been used in observational Q-learning \citep{moodie2012} and in learning treatment regimes with censored survival based on distances between clinical histories \citep{wang2024}. In the propensity-score implementation considered here, stage-2 records are matched within each first-treatment arm on similar second-stage propensities, using a vector of probabilities for more than two actions. To see the target of matching on the score alone, apply iterated expectation and the identified conditional mean of $T_2^{*}$, then use $A_2\indep(X,V_1,V_2)\mid E_2$ within $A_1=a_1$ from Section~\ref{sec:propensity}.
\begin{align*}
 &\E[T_2^{*}\mid A_1=a_1,A_2=a_2,E_2]\\
 &\quad=\E[Q_2(X,V_1,a_1,V_2,a_2)\mid A_1=a_1,A_2=a_2,E_2]\\
 &\quad=\E[Q_2(X,V_1,a_1,V_2,a_2)\mid A_1=a_1,E_2].
\end{align*}
The resulting mean averages over the measured histories in the score stratum. To estimate $Q_2(x,v_1,a_1,v_2,a_2)$, one can also match on nearby values of $(X,V_1,V_2)$ or use these variables in an outcome regression fitted to the matched data.

For example, let $w_{2i}^{\mathrm M}(x,v_1,a_1,v_2,a_2)$ be nonnegative local matching weights that sum to one over eligible donors and are positive only for records with $(A_{1i},A_{2i})=(a_1,a_2)$. A matched estimate of the terminal regression is
\begin{equation}
 \widehat Q_2(x,v_1,a_1,v_2,a_2)=
    \sum_i w_{2i}^{\mathrm M}(x,v_1,a_1,v_2,a_2)\widehat T_{2i}^{*}.
 \label{eq:bjmatch2}
\end{equation}
When $\widehat Q_2$ is available for every action in $\A_2$, its maximum at each observed reassessment state gives $\widehat G$. The first-stage fit uses new matched sets based on the baseline propensity $e_1$ and covariates $(X,V_1)$. Let $w_{1i}^{\mathrm M}(x,v_1,a_1)$ be the normalised weights on donors with $A_{1i}=a_1$. At each stage, donor selection uses the current treatment and variables measured before that decision. The first-stage estimator averages the response in \eqref{eq:bjfutureobs} over its matched donors.
\begin{align}
 \widehat Q_1(x,v_1,a_1)&=\sum_i w_{1i}^{\mathrm M}(x,v_1,a_1)
              \bigl\{\widehat T_{1i}^{*}+\widehat G(X_i,V_{1i},A_{1i},V_{2i})\bigr\}.
 \label{eq:bjmatch1}
\end{align}
Each first-stage donor contributes $\widehat G(X_i,V_{1i},A_{1i},V_{2i})$, evaluated at its observed reassessment state $V_{2i}$. Within the $A_1=a_1$ arm, averaging these donor contributions estimates the continuation integral against $F_{a_1,x,v_1}$ in \eqref{eq:bjtarget}.

With exact matching, the stage-2 donors have covariates $(X,V_1,V_2)=(x,v_1,v_2)$. Their first and second treatments are $a_1$ and $a_2$, respectively. By iterated expectation and \eqref{eq:stage2id}, their population mean of $T_2^{*}$ is $Q_2$ at that history and treatment. The stage-1 donors have $(X,V_1)=(x,v_1)$ and $A_1=a_1$. Their population mean of the full response in \eqref{eq:bjtarget} is $Q_1(x,v_1,a_1)$.

With continuous covariates, local matching needs sufficiently close matches and enough donors to estimate these means. To estimate the original first-stage contrast, $Q_2(x,v_1,a_1,v_2,a_2)$ must be estimable for every $a_2\in\A_2$ at almost every $v_2$ under $F_{a_1,x,v_1}$ for each candidate first action $a_1$. A limit on matching distance can leave some histories without a donor for a candidate action. Maximising over a smaller action set at those histories changes the decision problem. If a marginal regime comparison restricts the baseline population, that restriction defines the common population for the regimes being compared and should be stated as part of the estimand.

\section{Discussion}

The graphical formulation identifies the variables used to adjust for treatment selection and describes how the first treatment can affect survival after reassessment. In the observational graph, the distribution $F_{a_1,x,v_1}$ reflects the effect of the initial treatment on $V_2(a_1)$. Averaging over this distribution allows expected survival under optimal second-stage treatment to vary with the initial action. The clinical trial graph yields the common continuation value $B_{\mathrm{tr}}(x,v_1)$, which cancels from the first-stage contrast in \eqref{eq:contrast}. Estimating the second-stage rule and evaluating the full regime both require second-stage survival.

The graphs can also be used to examine the assumptions in a classroom exercise. Given the decision histories, feasible actions and survival endpoints, students can construct the DAG and split the treatment nodes to identify variables that block paths between natural assignments and counterfactual outcomes. They can then trace paths from the fixed initial action to reassessment and later survival, and examine whether the feasible second treatments depend on the first action. Removing the four arrows into treatment in Figure~\ref{fig:dag}B while retaining $A_1\to V_2$ gives a sequentially randomised version of the reversal example in Section~\ref{sec:examples}.

The same argument can be expressed through backward induction for $J>2$ stages. We assume finite mean total survival under the regimes being compared. At stages $j=2,\ldots,J$, the state $s$ is a measured summary of the history at decision $j$ and determines the finite, nonempty action set $\mathcal A_j(s)$. On the reached histories, we assume that the mean stage survival after assigning $a_j$ and, for $j<J$, the next-state law depend on the preceding history through $s$. Denote these interventional quantities by $m_j(s,a_j)$ and $P_j(ds'\mid s,a_j)$, and assume measurable versions and measurable rules attaining the statewise maxima. The action value $Q_j$ and its maximum $G_j$ then satisfy
\begin{align*}
 Q_J(s,a_J)&=m_J(s,a_J),\\
 Q_j(s,a_j)&=m_j(s,a_j)+\int G_{j+1}(s')\,P_j(ds'\mid s,a_j),\qquad 2\leq j<J,\\
 G_j(s)&=\max_{a_j\in\mathcal A_j(s)}Q_j(s,a_j),\qquad 2\leq j\leq J.
\end{align*}
At stage $J$, only the current stage mean contributes. At an earlier stage, the next treatment can be chosen after observing $s'$. The integral therefore averages the optimal future value $G_{j+1}(s')$ over the next-state law under $(s,a_j)$. Adding the current stage mean gives the recursion for $Q_j$.

For the cancellation criterion, take the state $s$ without the first-treatment label. The condition on the state summary then means that at a given state the post-stage-1 means, transition laws and feasible actions are common across first actions. At the final stage, maximising the common $m_J$ over the common action set gives a common $G_J$. Working backwards, each earlier $G_j$ is common because its stage mean, transition law, action set and next-stage value $G_{j+1}$ are common. Let $P_1(ds\mid x,v_1,a_1)$ denote the stage-2 state law under the first action. The value of selecting $a_1$ and then treating optimally is
\[
 Q_1(x,v_1,a_1)=m_1(x,v_1,a_1)+\int G_2(s)\,P_1(ds\mid x,v_1,a_1).
\]
When this law is also common across first actions, the integral cancels from every first-stage contrast. Treatment-dependent eligibility can change the feasible actions or subsequent survival and must then enter the recursion.

\section*{Funding information}

This work received no funding.

\section*{Conflict of interest}

The author declares no conflict of interest.

\section*{Data availability}

No datasets were generated or analysed in this study.

\section*{Use of generative AI}

OpenAI Codex was used to assist with drafting and revising parts of the manuscript and checking mathematical derivations.

\end{document}